\documentclass[manuscript]{aastex701}
\usepackage{amsmath}
\usepackage{graphicx}
\usepackage{subcaption} 
\usepackage{threeparttable}
\usepackage{multirow}
\usepackage{booktabs}

\begin{document}

\title{Barium Stars in Gaia DR4}

\author[]{Xiuhui Chen}
\affiliation{College of Mathematics and Physics, Hunan University of Arts and Science, Changde 415000, People's Republic of China}
\email[show]{chenxh@huas.edu.cn}

\author[]{Dejian Liu}
\affiliation{College of Mathematics and Physics, China Three Gorges University, Yichang 443000, People’s Republic of China}
\affiliation{Center for Astronomy and Space Sciences, China Three Gorges University, Yichang 443000, People’s Republic of China}
\email[]{}

\author[]{Xianjin Shen}
\affiliation{Purple Mountain Observatory, Chinese Academy of Sciences, Nanjing 210008, People’s Republic of China}
\affiliation{University of Science and Technology of China, Jinzhai Road, Hefei 230026, People’s Republic of China}
\email[]{}

\author[]{Ying-jie Li}
\affiliation{Purple Mountain Observatory, Chinese Academy of Sciences, Nanjing 210008, People’s Republic of China}
\affiliation{University of Science and Technology of China, Jinzhai Road, Hefei 230026, People’s Republic of China}
\email[]{}

\author[]{Zehao Lin}
\affiliation{Purple Mountain Observatory, Chinese Academy of Sciences, Nanjing 210008, People’s Republic of China}
\email[]{}

\author[]{Jingjing Li}
\affiliation{Purple Mountain Observatory, Chinese Academy of Sciences, Nanjing 210008, People’s Republic of China}
\affiliation{University of Science and Technology of China, Jinzhai Road, Hefei 230026, People’s Republic of China}
\email[]{}

\begin{abstract}
Barium stars provide important laboratories for studying binary mass transfer and the associated nucleosynthesis. Understanding their formation and evolution requires a detailed characterization of their binary properties, yet direct measurements of orbital inclinations remain challenging. Using Gaia DR4 multi-epoch astrometric and radial velocity (RV) measurements, a sample of 1140 barium stars is investigated, yielding 148 high-significance orbital solutions. 
Simultaneous astrometric and RV fitting provides the first direct astrometric measurements of orbital inclinations for a large sample of barium-star binaries, with component masses derived from the joint fits.
Among these systems, five emerge as candidates for barium-star binaries hosting massive white dwarfs or neutron stars, while 12 lie above the conservative Ba/S envelope in the orbital period--eccentricity diagram, potentially pointing to non-canonical evolutionary pathways for Ba stars. 
For the 148 systems, the compact-object-to-Ba-star mass-ratio distribution peaks at $\sim$0.46, with a 68\% interval of $\sim$0.31--0.62. The inclination-corrected mass function and compact-object mass distributions peak at $\sim$0.07 and $\sim$0.63 $M_{\odot}$, respectively, with 68\% intervals of $\sim$0.03--0.12 and $\sim$0.53--0.91 $M_{\odot}$.
These results establish a new astrometric basis for characterizing barium-star binaries and investigating binary evolution.
\end{abstract}

\keywords{\uat{Astrometric binary stars}{79} --- \uat{ Barium stars}{135}---\uat{Compact binary stars}{283} --- \uat{Radial velocity}{1332}}


\section{Introduction} \label{sect:intro}

Barium (Ba) stars are late-type stars characterized by enhanced surface abundances of Ba and other $s$-process elements, acquired through mass transfer from a companion during its asymptotic giant branch (AGB) phase \citep{Cseh+2018}. The companion subsequently evolves into a white dwarf (WD), making Ba stars natural laboratories for studying binary interactions and constraining WD companion masses \citep{Bidelman-Keenan1951, McClure+1980, Jorissen2003, Escorza+2023}. Ba dwarfs and CH subgiants are less evolved counterparts of Ba giants, sharing a similar mass-transfer origin \citep{Escorza+2019}. Systematic studies of their orbital properties and companion masses provide observational constraints on AGB binary interaction and its associated mass and angular-momentum losses \citep{Jorissen+2019, Escorza+2020, Escorza+2023}, as well as on $s$-process nucleosynthesis in AGB stars \citep{Bisterzo+2010}. Ba stars thus provide valuable constraints on binary evolution and AGB mass loss.

A major challenge in determining Ba star companion masses is the lack of orbital inclination constraints. Radial velocity (RV) measurements provide only the mass function, $f(m) = (M_2\sin i)^3/(M_1+M_2)^2$, where $M_1$ and $M_2$ are the masses of the Ba star and its compact companion, respectively \citep{Jorissen+2019, Escorza+2019}. This leaves an intrinsic degeneracy between $i$ and $M_2$ \citep{Escorza+2023}, requiring assumptions about orbital orientations or statistical population analyses to estimate companion masses \citep{Jorissen+2019, Escorza+2019}. Direct inclination constraints are therefore essential for determining individual companion masses \citep{Escorza+2023}.

Ba star orbital inclinations can be constrained through three main approaches. I. Joint RV and astrometric orbital fitting: \citet{Escorza+2019} derived inclinations and WD companion masses for four of 60 Ba dwarfs and CH subgiants, while \citet{Escorza+2023} extended this approach using archival RVs and Hipparcos and Gaia DR3 astrometry, although without epoch astrometry. This approach has also been widely applied to other binary systems by combining Gaia astrometry with ground-based RV measurements \citep[e.g.,][]{Chakrabarti+2023, GaiaBH1+2023, GaiaBH2+2023, Escorza+2023, GaiaNS1+2024, GaiaNSothers+2024, GaiaNS2026, GaiaDR4BH, Li+2026ApJ, Liu+2026}. II. Ellipsoidal modulation modeling in tidally distorted systems \citep{Morris1985} has limited applicability to Ba stars, with significant photometric variations reported in only a few systems \citep{Jorissen+1992}. III. Combining projected rotational velocities ($v\sin i$) with assumptions of tidal synchronization and spin--orbit alignment \citep{Masuda-Winn2020}. However, tidal synchronization is unlikely for most Ba giants, whose orbital periods typically range from tens to thousands of days \citep{Abt-Boonyarak2004, Jorissen+2019}. The system o1 Ori illustrates this limitation: its very small mass function, $(2.7\pm0.2)\times10^{-5}$ $M_{\odot}$, implies an almost face-on orbit ($i\sim3.7^\circ$--$5.7^\circ$) for the adopted companion mass \citep{Jorissen+2019}.

The multi-epoch astrometric and RV data from Gaia DR4 provide a new opportunity to constrain the orbital inclinations of Ba stars. By jointly fitting the astrometric and RV measurements of the visible component, the orbital elements, including the inclination, are simultaneously determined, and the companion mass can be inferred with the visible-star mass as an input \citep[e.g.,][]{GaiaBH3+2024, GaiaDR4BH, Liu+2026_OB}. Since both data sets are obtained by the same instrument, cross-instrument systematic offsets are avoided, providing a more self-consistent basis for orbital modeling.

In this work, a sample of Ba stars is compiled, and Gaia DR4 multi-epoch astrometric and RV measurements are jointly modeled to derive orbital inclinations, other orbital elements, mass functions, and companion masses, as well as to examine their distributions.

\section{Data and Methods} \label{sec:data}

\subsection{Data}\label{dec:data-data}

The Ba star sample was compiled from seven catalogs: \citet{Lu1991}, \citet{Watanabe+1993}, \citet{de-Castro+2016}, \citet{Escorza+2017}, \citet{Escorza+2019}, \citet{Norfolk+2019}, and \citet{Yang+2026}. Dwarf, strong, and mild Ba stars were treated together. After cross-matching with Gaia DR3 and removing duplicates based on source ID, 1,156 stars were retained. Excluding sources with Gaia DR3 parallaxes below 0.2 mas and no more than seven RV epochs left 1,140 sources.

Gaia DR4 multi-epoch astrometry and RV data were retrieved for these sources, yielding 1,140 astrometric records and RV measurements for 1,043 sources, 25 of which had fewer than seven RV epochs. Fourteen potential double-lined spectroscopic binaries, identified by two velocity components in Gaia DR4, were excluded. Their Gaia DR4 source IDs are 2972500243694521984, 1916954478140560640 (HD 220117), 1851857686061516800 (HD 202314), 1297158777130486144 (HD 148897), 5799647966495280256 (HD 129330), 2265889028699755008 (HD 176524), 1863957811531587840 (HD 196673), 1833669667809084032 (HD 192060), 3814913686020080384 (HD 95345), 6714027605939931520 (HD 177996), 5281670753051921408 (HD 50716), 1547805440663969920 (HD 107950), 2741042806844352256, and 5452143262068702464.

\subsection{Methods}\label{sec:data-method}

Only sources with at least seven RV epochs were fitted. The selection of along-scan (AL) astrometry \citep{GaiaDR4Astrometry} and RV data \citep{GaiaDR4RV}, as well as the fitting procedure, followed \citet{Liu+2026_OB}, which adopted the Gaia BH3 Keplerian model. \footnote{\url{https://www.cosmos.esa.int/web/gaia/gaia-bhthree}}For each source, AL-only, RV-only, and joint AL-RV fits were performed using both single-star and binary models. Their Bayesian information criterion (BIC) values were compared through $\Delta\mathrm{BIC} = \mathrm{BIC}_{\rm single} - \mathrm{BIC}_{\rm binary}$, with larger values favoring the binary model.

Sources were classified into grades A and B. Grade A requires $\Delta\mathrm{BIC} > 10$ for all three fits, period differences of $\leq$10\% between individual and joint solutions, RV semi-amplitude differences of $\leq$20\% among the three solutions, at least 12 effective RV epochs, and a maximum phase gap of $\leq$0.30. Grade B adopts the same BIC and period criteria, but relaxes the limits to $\leq$30\% in RV semi-amplitude differences, at least seven effective RV epochs, and a maximum phase gap of $\leq$0.40. Grade A sources are considered relatively reliable, whereas grade B sources are included only as supplementary references.

We assume that the Ba star dominates the system's emission, so that its orbital motion is traced by both Gaia astrometry and RV measurements. The fitted orbital period $P$, eccentricity $e$, RV semi-amplitude $K_1$, and inclination $i$ yield the inclination-corrected mass function:
\begin{equation}
f_M = \frac{P K_1^3 (1-e^2)^{3/2}}{2\pi G \sin^3 i}
= \frac{M_2^3}{(M_1+M_2)^2},
\end{equation}
where $M_2$ and $M_1$ are the companion and Ba star masses, respectively. The latter is adopted from the Gaia FLAME estimate based on Radial Velocity Spectrometer (RVS) data \citep{Creevey+26}. The companion mass is derived from $f_M$ and $M_1$. The Ba star Roche lobe radius at periastron is also estimated \citep{Jorissen+2019}:
\begin{equation}
R_{\rm Roche} = a(1-e)\left[0.38 + 0.2\log_{10}\left(\frac{M_1}{M_2}\right)\right],
\quad
a = \frac{a_1}{\varpi}\frac{M_1+M_2}{M_2},
\end{equation}
where $a_1$ is the angular orbital semimajor axis and $\varpi$ is the parallax. The estimated $R_{\rm Roche}$ values are provided for reference only, as Ba star radii are not estimated in this work.

\section{Results and Discussion}\label{sec:result}

\begin{figure}[htbp]
    \centering
    \includegraphics[width=0.8\linewidth]{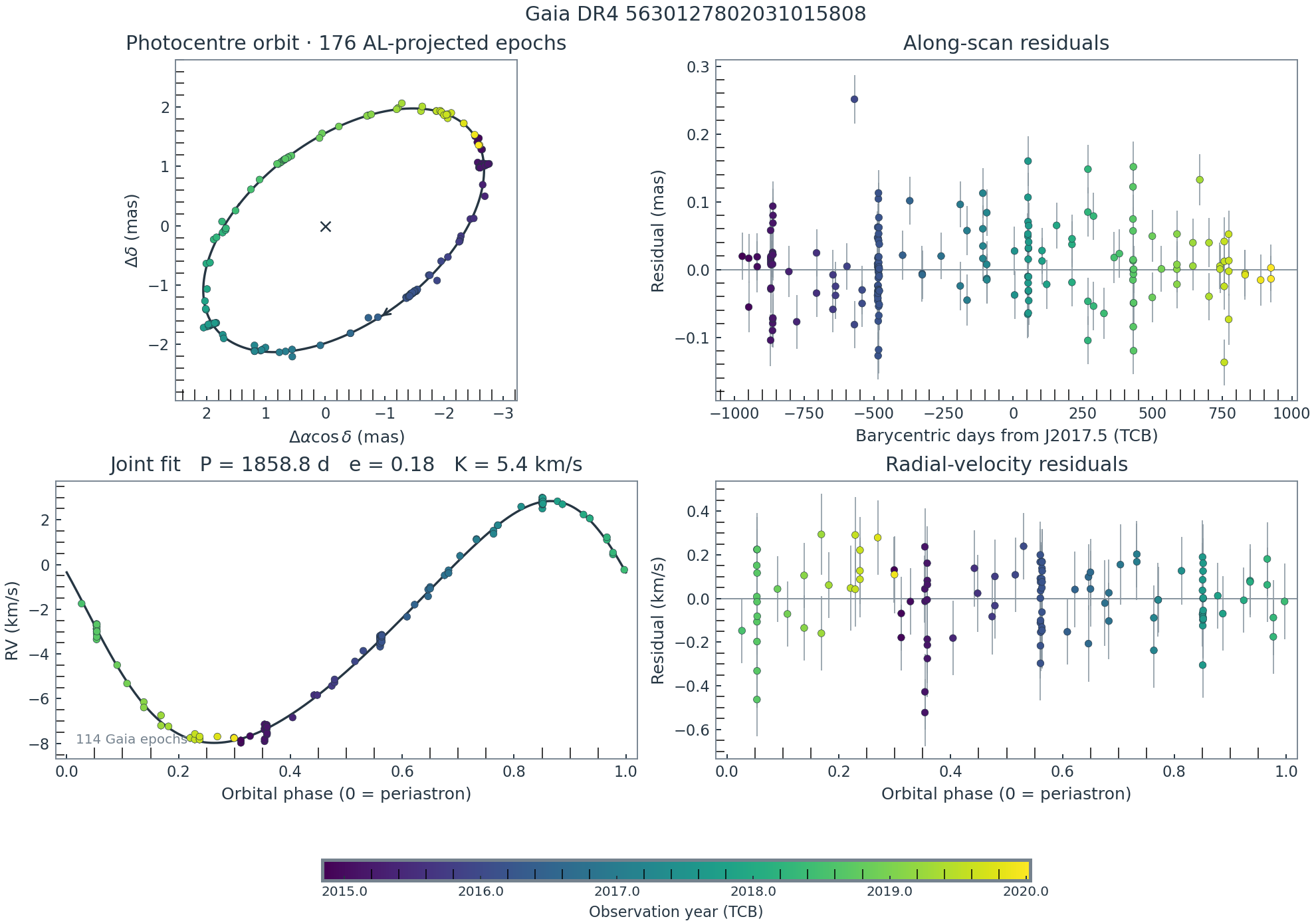}
    \caption{Joint fit to Gaia DR4 5630127802031015808 (HD 82221). The left panels show the photocenter orbit projected onto the sky (top), with colors indicating the observation epochs, and the RV curve folded at the best-fit orbital period (bottom). The right panels show the corresponding AL and RV residuals.
    \label{fig:example}}
\end{figure}

A total of 180 sources passed our selection criteria, including 148 grade A and 32 grade B sources. Figure~\ref{fig:example} shows the joint orbital fit for the Ba star HD 82221 (Gaia DR4 ID 5630127802031015808). The fitting results for seven grade A and four grade B Ba stars are presented in Table~\ref{tab:ba_sample}, with the full results available in the machine-readable table. The Gaia NSS tables \texttt{nss\_two\_body\_orbit} or \texttt{nss\_two\_body\_orbit\_supp} \citep{GaiaDR4Astrometry} provide orbital solutions for 174 sources, comprising 143 grade A and 31 grade B sources.

\begin{sidewaystable}
    \centering
    \setlength{\tabcolsep}{1.5 pt}
    \tiny
    \caption{Orbital Solutions and Mass Estimates for Ba Stars\label{tab:ba_sample}}
    \begin{tabular}{lccccccccccccc}
      \toprule
    Source ID & Name & $\varpi$ & $P$ & $e$ & $i$ & $a_1$ & $K_1$ & $f_M$ & $M_1$ & $M_2$ & $R_{\rm Roche}$ & Ref &  NSS solution type  \\ 
    & & [mas] & [days] & & [deg] & [mas] & [km s$^{-1}$] & $M_{\odot}$ & $M_{\odot}$ & $M_{\odot}$ & $R_{\odot}$ & & \\
    (1) & (2) & (3) & (4) & (5) & (6) & (7) & (8) & (9) & (10) & (11) & (12) & (13) & (14)\\
      \midrule
6079791675129253504 & ...        & $0.045 \pm 0.006$ & $1635.148 \pm 40.473$  & $0.205 \pm 0.073$ &  $34.24 \pm 5.47$ & $0.088 \pm 0.006$ &  $7.593 \pm 0.631$ & $0.3907 \pm 0.1425$ & $5.60_{-0.11}^{+0.17}$ & $3.09_{-0.16}^{+0.16}$ & $231.67_{-32.31}^{+35.35}$ & 5 &	SB1             \\
3411590688985323520 & ...        & $0.058 \pm 0.006$ & $1229.380 \pm 21.737$  & $0.173 \pm 0.049$ &  $37.43 \pm 5.62$ & $0.066 \pm 0.004$ &  $6.230 \pm 0.393$ & $0.1310 \pm 0.0452$ & $7.16_{-0.14}^{+0.28}$ & $2.27_{-0.09}^{+0.09}$ & $247.31_{-24.21}^{+25.28}$ & 5 &	SB1             \\
5955189584328400384 & ...        & $0.417 \pm 0.005$ &  $229.996 \pm 0.281$   & $0.424 \pm 0.014$ &  $97.62 \pm 2.12$ & $0.199 \pm 0.003$ & $24.711 \pm 0.471$ & $0.2744 \pm 0.0115$ & $2.10_{-0.18}^{+0.26}$ & $1.54_{-0.07}^{+0.11}$ &  $56.64_{-3.07}^{+3.26}$   & 5 &	AstroSpectroSB1	\\
6374852561104243840 & ...        & $0.222 \pm 0.004$ &  $510.142 \pm 1.304$   & $0.048 \pm 0.027$ & $151.30 \pm 1.05$ & $0.157 \pm 0.003$ &  $7.243 \pm 0.199$ & $0.1808 \pm 0.0140$ & $2.79_{-0.16}^{+0.26}$ & $1.49_{-0.03}^{+0.04}$ &  $86.95_{-4.05}^{+4.55}$   & 5 &	Orbital and SB1	\\
6420461918334416000 & ...        & $0.224 \pm 0.004$ & $1740.152 \pm 23.755$  & $0.080 \pm 0.018$ & $153.85 \pm 1.20$ & $0.338 \pm 0.004$ &  $4.177 \pm 0.180$ & $0.1521 \pm 0.0092$ & $3.13_{-0.27}^{+0.24}$ & $1.48_{-0.04}^{+0.04}$ & $182.26_{-11.51}^{+11.53}$ & 5 &	Orbital        	\\
6759389362595509248 & ...        & $0.188 \pm 0.006$ &  $648.003 \pm 3.432$   & $0.133 \pm 0.028$ &  $67.80 \pm 3.22$ & $0.135 \pm 0.004$ & $11.245 \pm 0.321$ & $0.1171 \pm 0.0107$ & $3.74_{-0.24}^{+0.23}$ & $1.47_{-0.07}^{+0.07}$ & $201.81_{-11.29}^{+11.98}$ & 5 &	Orbital and SB1	\\
4825523167263265664 & ...        & $0.116 \pm 0.005$ & $1347.114 \pm 23.268$  & $0.065 \pm 0.045$ &  $96.12 \pm 3.08$ & $0.146 \pm 0.007$ & $10.081 \pm 0.467$ & $0.1445 \pm 0.0201$ & $3.12_{-0.12}^{+0.17}$ & $1.44_{-0.09}^{+0.10}$ & $352.22_{-28.68}^{+29.85}$ & 5 &	AstroSpectroSB1	\\
... \\
\midrule
\multicolumn{14}{l}{Grad = A (32)} \\
\midrule
6087759526657902464 & ...        & $0.129 \pm 0.008$ &  $200.340 \pm 0.475$   & $0.138 \pm 0.028$ &  $47.70 \pm 6.71$ & $0.049 \pm 0.004$ & $15.359 \pm 0.534$ & $0.1807 \pm 0.0569$ & $3.65_{-0.15}^{+0.24}$ & $1.74_{-0.06}^{+0.07}$ &  $72.01_{-3.74}^{+3.86}$   & 5 &	SB1            	\\
3337834353779474432 & ...        & $0.078 \pm 0.009$ &  $360.738 \pm 1.288$   & $0.073 \pm 0.067$ & $143.88 \pm 8.68$ & $0.041 \pm 0.004$ &  $9.374 \pm 0.552$ & $0.1491 \pm 0.0885$ & $3.25_{-0.23}^{+0.23}$ & $1.50_{-0.06}^{+0.06}$ &  $86.19_{-7.30}^{+7.34}$   & 2 & SB1             \\
6734820195484477952 & ...        & $0.135 \pm 0.010$ &  $649.174 \pm 5.383$   & $0.097 \pm 0.054$ & $128.36 \pm 5.50$ & $0.102 \pm 0.006$ &  $9.991 \pm 0.484$ & $0.1372 \pm 0.0305$ & $3.33_{-0.24}^{+0.16}$ & $1.47_{-0.08}^{+0.07}$ & $167.64_{-12.86}^{+13.94}$ & 5 & AstroSpectroSB1 \\
5339073433342360320 & ...        & $0.300 \pm 0.005$ &  $305.465 \pm 0.964$   & $0.260 \pm 0.084$ &  $23.55 \pm 1.95$ & $0.148 \pm 0.005$ &  $7.284 \pm 0.760$ & $0.1726 \pm 0.0207$ & $2.72_{-0.12}^{+0.18}$ & $1.44_{-0.05}^{+0.05}$ &  $39.58_{-5.30}^{+5.51}$   & 5 & SB1             \\
... \\
      \bottomrule
    \end{tabular}
    \begin{flushleft}\noindent\textbf{Notes.} 
    Columns (1) and (2) give the Gaia DR4 source ID and Ba star designation, respectively. The designation is left blank when the source is identified by its Gaia designation. Columns (3)--(9) list the parallax, orbital period, eccentricity, inclination, angular semimajor axis of the photocenter orbit, RV semi-amplitude, and inclination-corrected mass function, respectively. Column (10) gives the visible-star mass from the Gaia DR4 RVS-based FLAME estimate \citep{Creevey+26}. Columns (11) and (12) give the compact-object mass and the Ba star's Roche lobe radius at periastron, respectively. Column (13) lists the reference for the Ba star, retaining only the most recent catalog source: 1. \citet{Escorza+2017}; 2. \citet{Norfolk+2019}; 3. \citet{Escorza+2019}; 4. \citet{de-Castro+2016}; 5. \citet{Yang+2026}; 6. \citet{Lu1991}; 7. \citet{Watanabe+1993}. Columns (14): The Gaia non-single-star solution \citep{GaiaDR4Astrometry}. \\
    (This table is available in its entirety in machine-readable form.)
    \end{flushleft}
\end{sidewaystable}

\begin{figure}[htbp]
    \centering
    \begin{subfigure}[b]{0.38\linewidth}
        \centering
        \includegraphics[width=\linewidth]{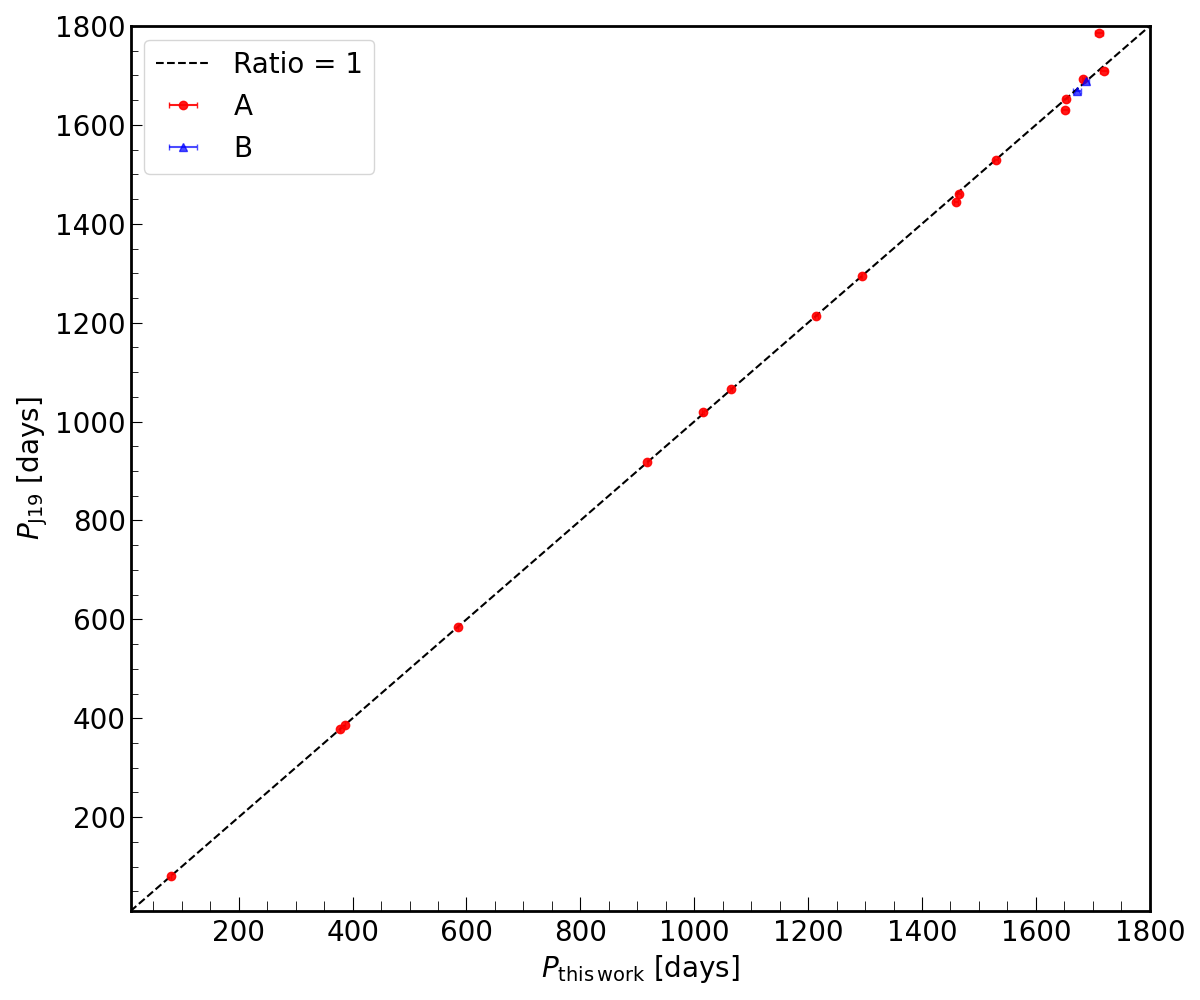} 
        \caption{Comparison of $P$}
    \end{subfigure}
    \begin{subfigure}[b]{0.38\linewidth}
        \centering
        \includegraphics[width=\linewidth]{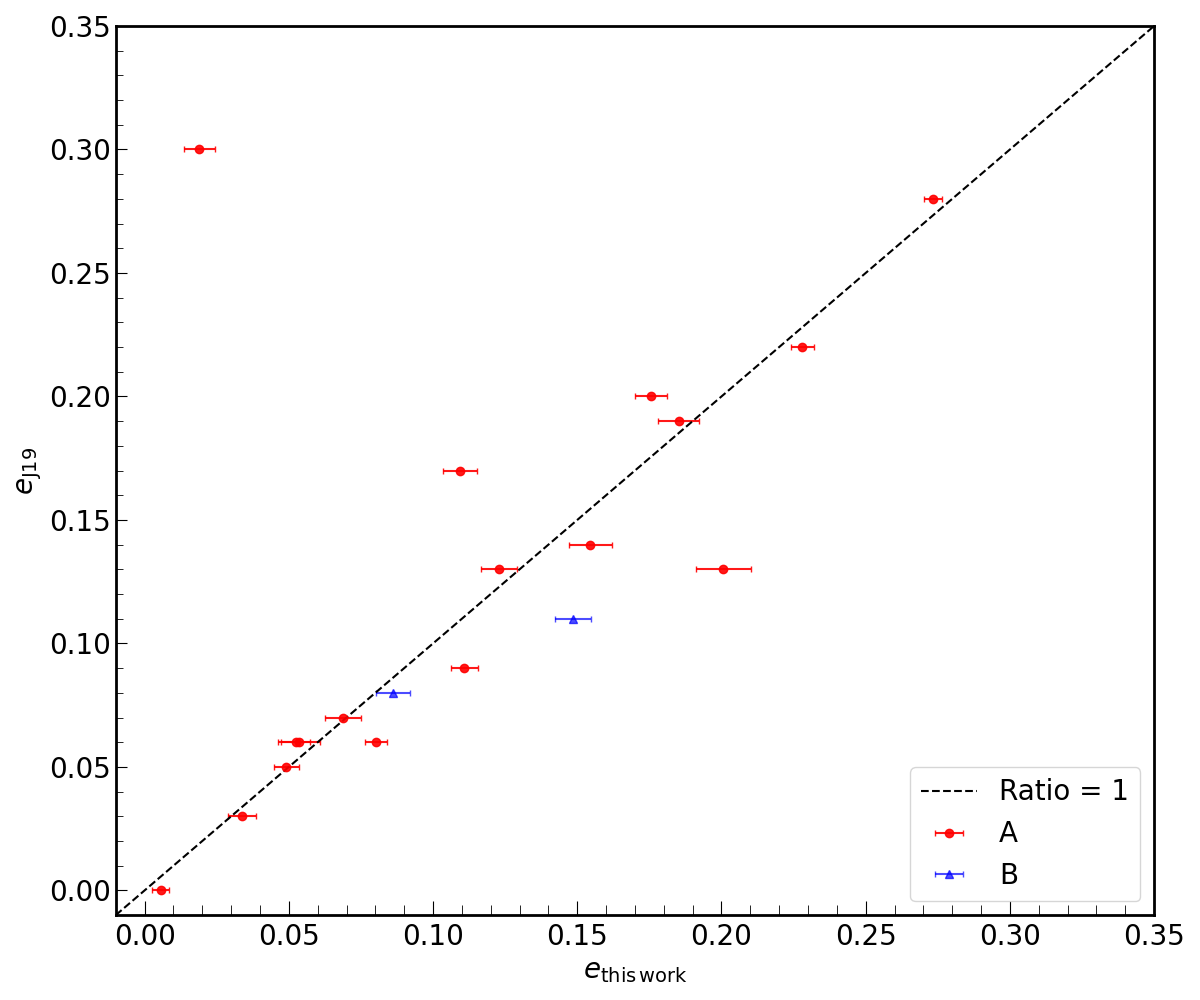}
        \caption{Comparison of $e$}
    \end{subfigure}
    \caption{Comparison of the orbital period $P$ (a) and eccentricity $e$ (b) derived in this work ($P_{\rm this\,work}$ and $e_{\rm this\,work}$) with those reported by \citet{Jorissen+2019} ($P_{\rm J19}$ and $e_{\rm J19}$). Grades A and B are shown in red and blue, respectively. The dashed lines indicate equality between the two sets of measurements.
    \label{fig:compare}}
\end{figure}

The fitted $P$ and $e$ were compared with the values reported by \citet{Jorissen+2019}. Nineteen sources overlap with their sample, comprising 17 Grade A and 2 Grade B sources. As shown in Figure~\ref{fig:compare}, the results for all 19 sources are in good agreement between the two studies. Taking \citet{Jorissen+2019} as the reference, the maximum and median relative deviations are approximately 4\% and 0.2\% for $P$, and 94\% and 11\% for $e$, respectively.

\subsection{Distributions of Orbital and Mass Parameters}\label{sec:result-paramter}

\begin{figure}[htbp]
    \centering
    \begin{subfigure}[b]{0.38\linewidth}
        \centering
        \includegraphics[width=\linewidth]{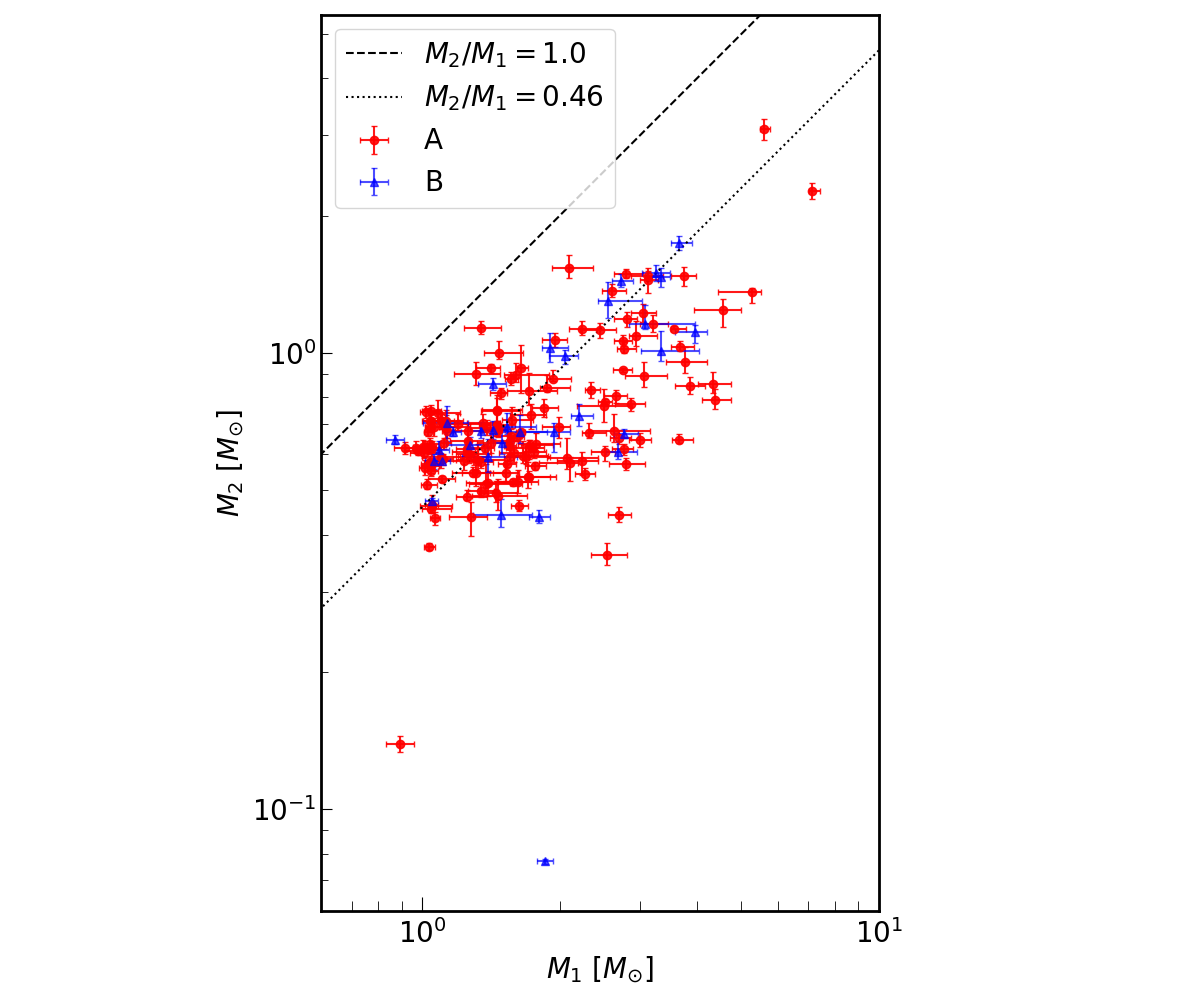}   
        \caption{$M_1$ versus $M_2$}
    \end{subfigure}
    \begin{subfigure}[b]{0.38\linewidth}
        \centering
        \includegraphics[width=\linewidth]{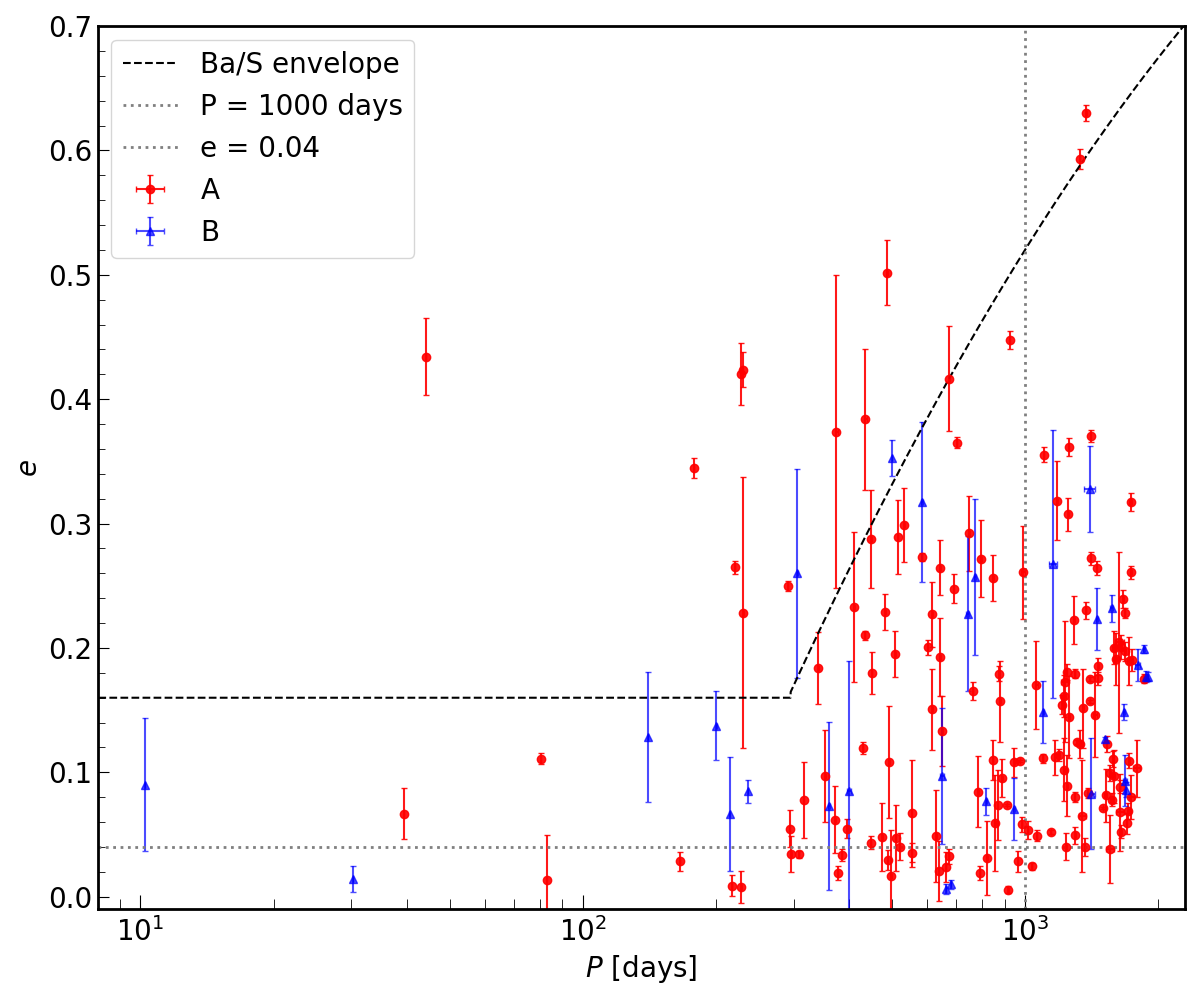}
        \caption{$P$ versus $e$}
    \end{subfigure}
    \caption{Parameter distributions and correlations. (a) Ba star mass $M_1$ versus companion mass $M_2$. The dashed and dotted lines indicate mass ratios of 1 and 0.46, respectively. (b) Orbital period $P$ versus eccentricity $e$. The dashed line indicates the conservative Ba/S envelope from \citet{Jorissen+1998} and \citet{Van-der-Swaelmen+2017}, while the dotted lines mark $P = 1000$ days and $e = 0.04$. Grades A and B are shown in red and blue, respectively. 
    \label{fig:q-P-e}}
\end{figure}

\begin{figure}[htbp]
    \centering
    \begin{subfigure}[b]{0.32\linewidth}
        \centering
        \includegraphics[width=\linewidth]{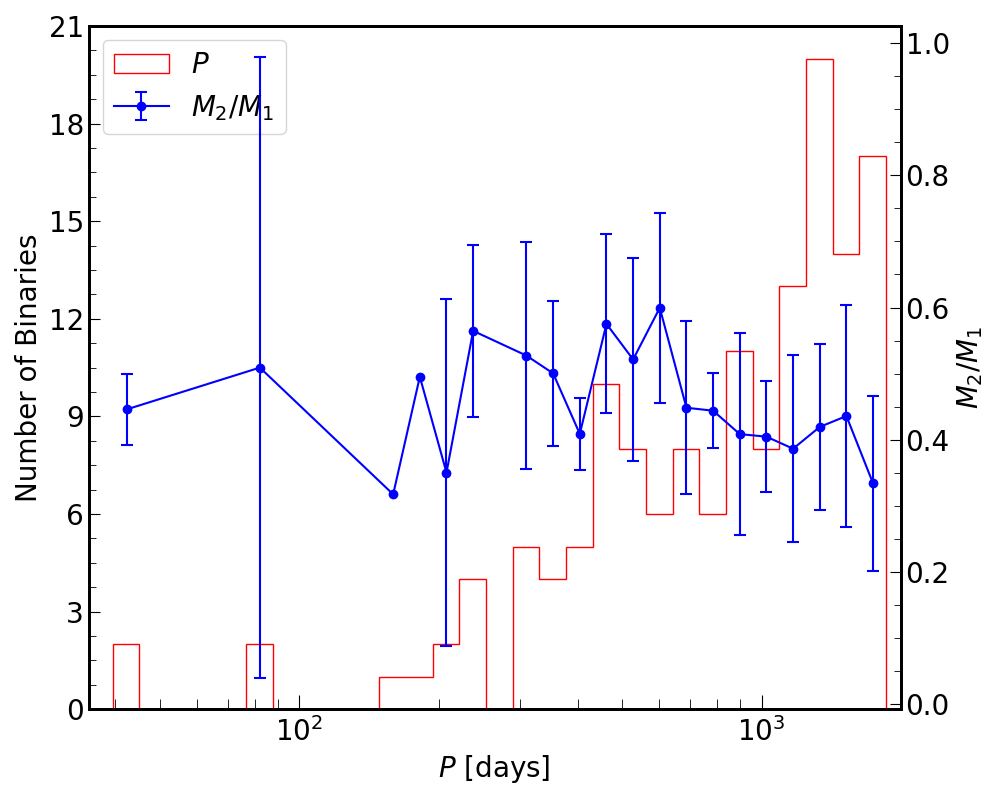}
        \caption{Distribution of $P$}
    \end{subfigure}
    \begin{subfigure}[b]{0.32\linewidth}
        \centering
        \includegraphics[width=\linewidth]{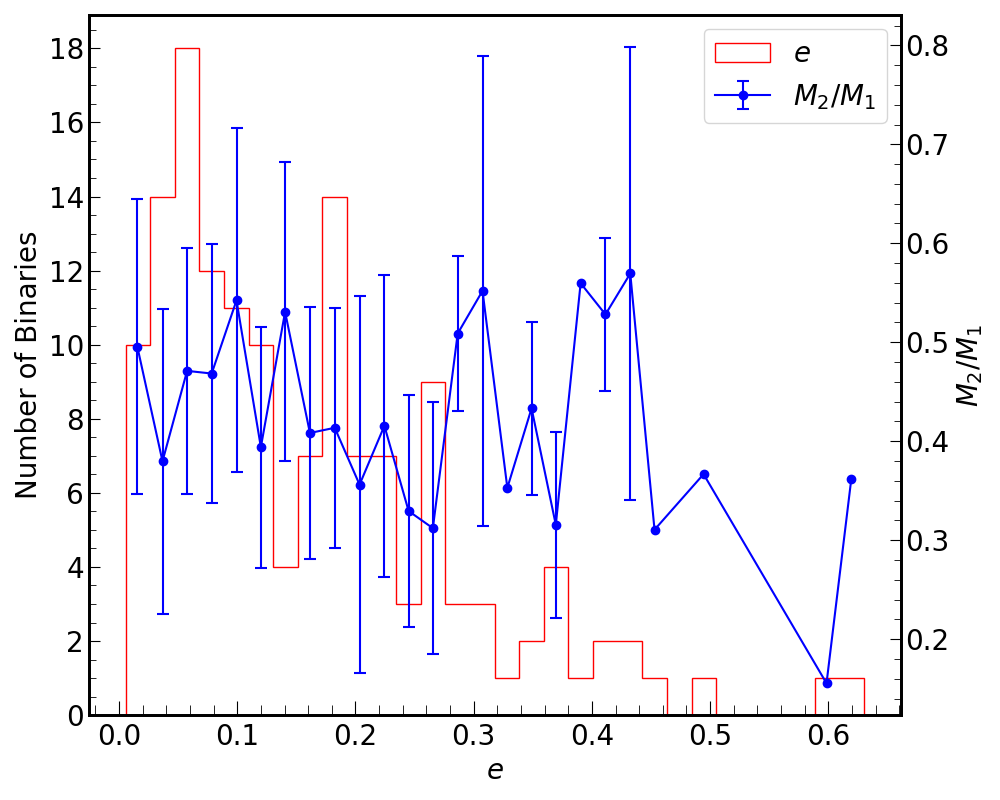}
        \caption{Distribution of $e$}
    \end{subfigure}
    \begin{subfigure}[b]{0.32\linewidth}
        \centering
        \includegraphics[width=\linewidth]{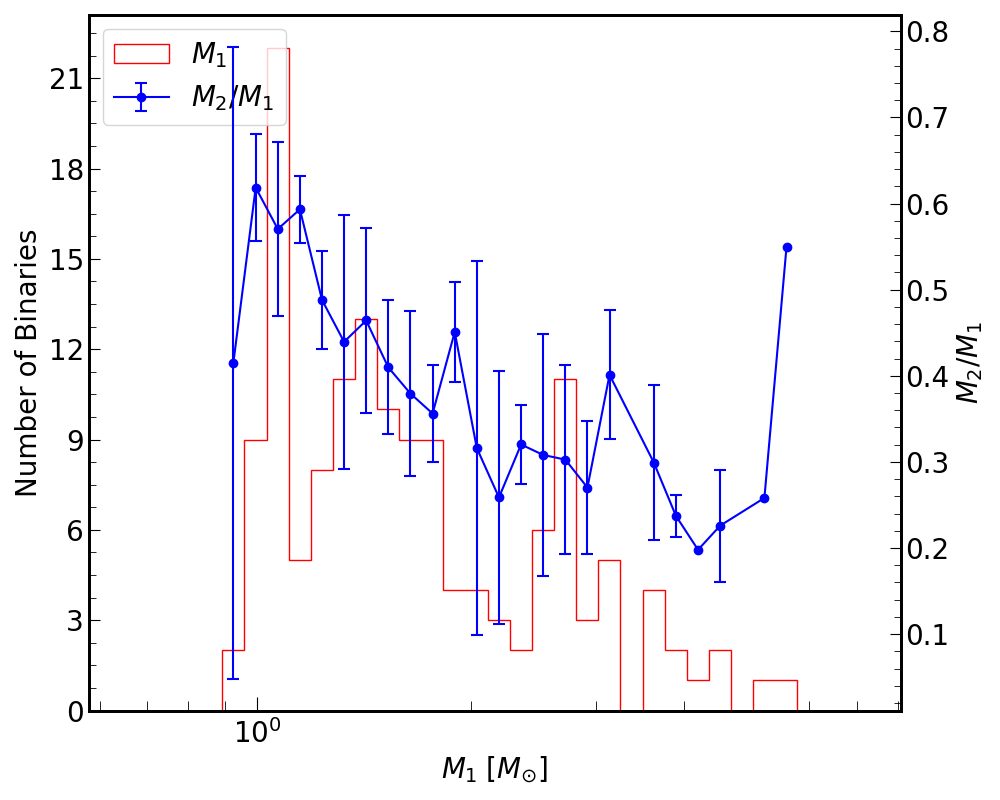}
        \caption{Distribution of $M_1$}
    \end{subfigure}
    \begin{subfigure}[b]{0.32\linewidth}
        \centering
        \includegraphics[width=\linewidth]{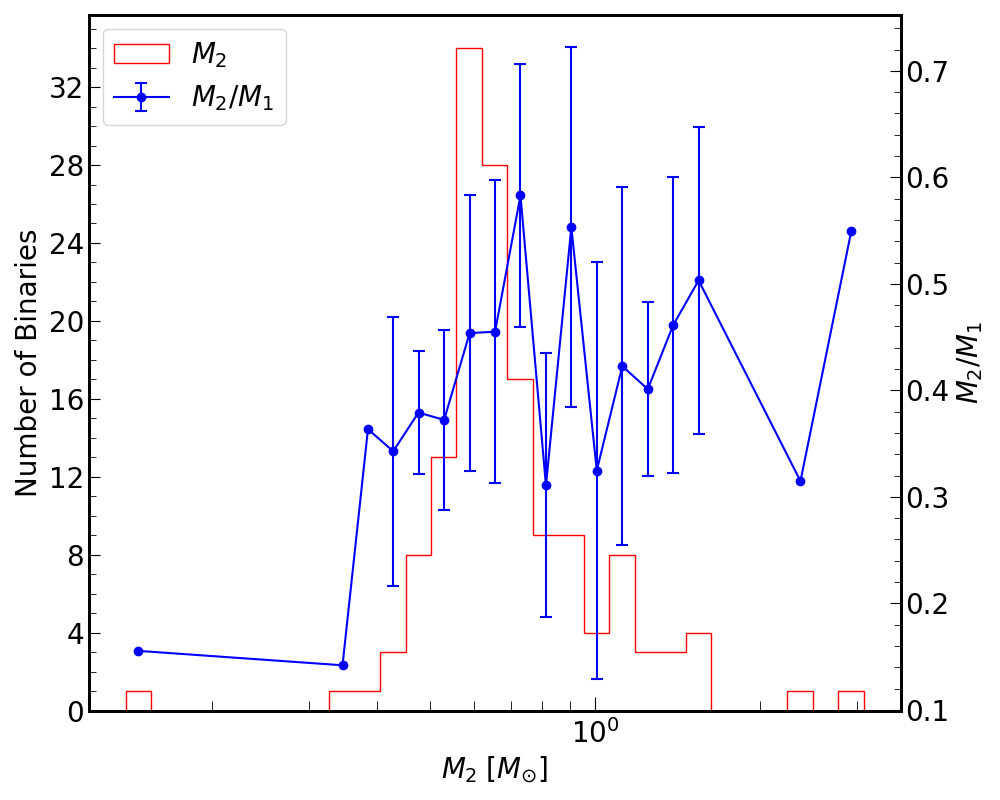}
        \caption{Distribution of $M_2$}
    \end{subfigure}
    \begin{subfigure}[b]{0.32\linewidth}
        \centering
        \includegraphics[width=\linewidth]{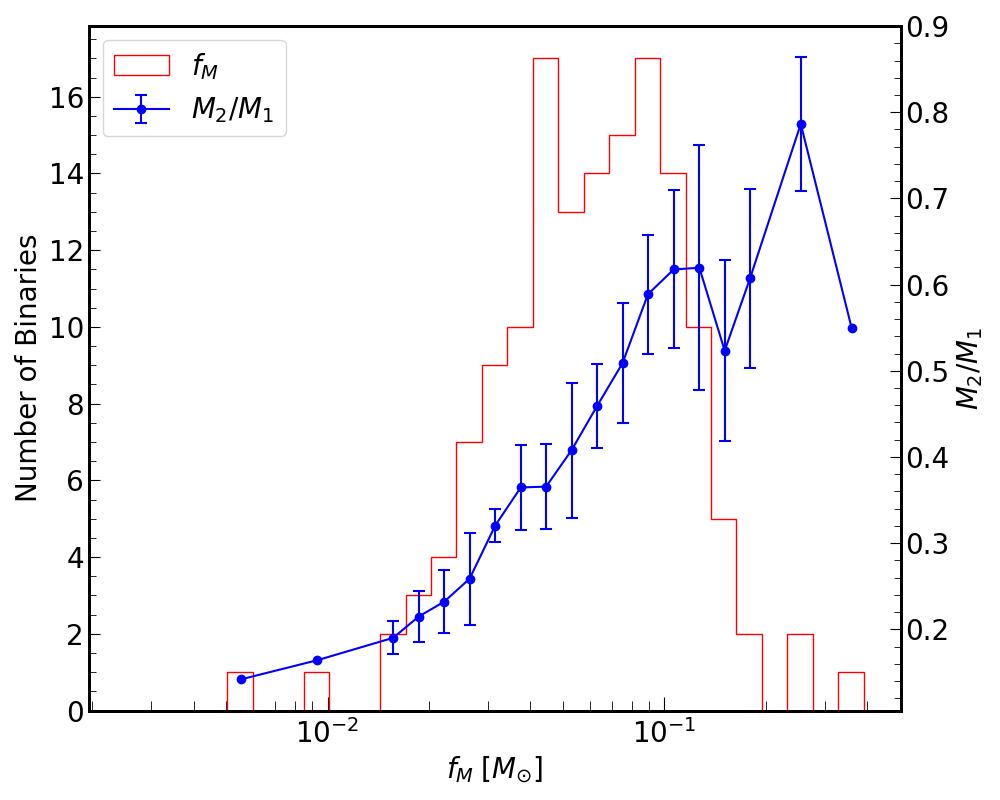}
        \caption{Distribution of $f_M$}
    \end{subfigure}
    \begin{subfigure}[b]{0.32\linewidth}
        \centering
        \includegraphics[width=\linewidth]{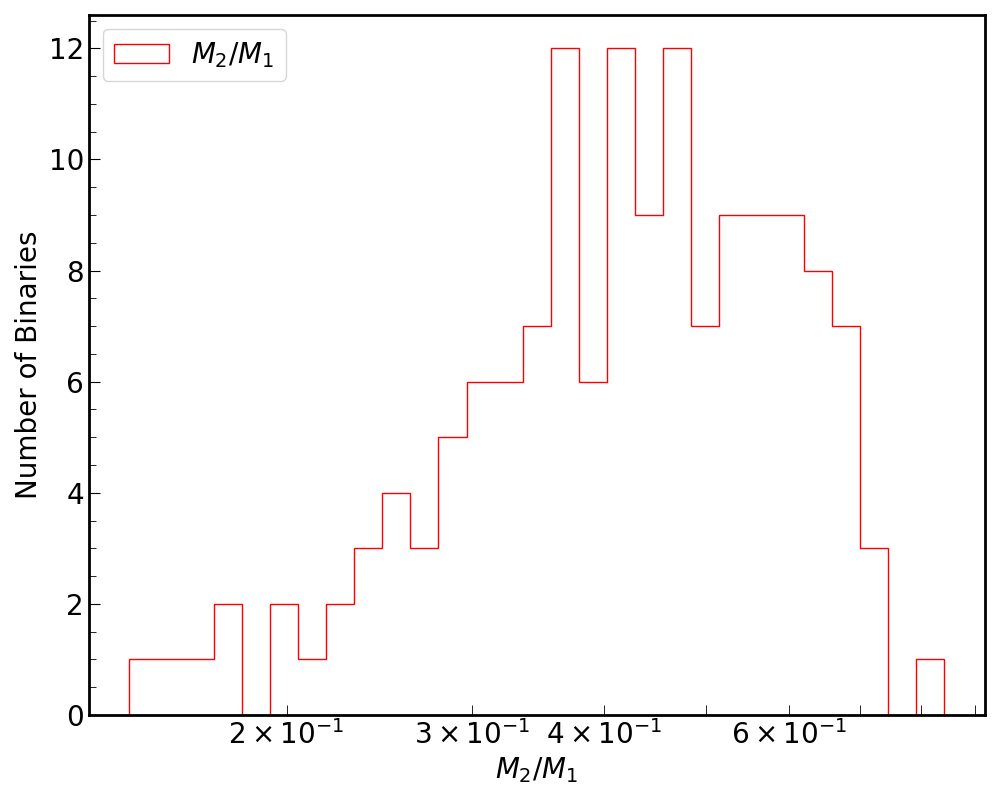}
        \caption{Distribution of $q$}
    \end{subfigure}    
    \caption{Distributions of the orbital period $P$ (a), eccentricity $e$ (b), primary mass $M_1$ (c), companion mass $M_2$ (d), and inclination-corrected mass function $f_M$ (e), together with the correlations of these parameters with the mass ratio $q=M_2/M_1$ and the distribution of $q$ (f). Histograms show the distributions of the respective parameters. The solid blue curves with error bars indicate the median and standard deviation (std) of $q$ in each histogram bin.\label{fig:distribution}}
\end{figure}

Figure~\ref{fig:q-P-e} shows the distributions in the $M_1$--$M_2$ and $P$--$e$ planes. Figure~\ref{fig:distribution} presents the distributions of $P$, $e$, $M_1$, $M_2$, and $f_M$ as functions of the mass ratio $q=M_2/M_1$, together with the distribution of $q$. The following analysis is restricted to Grade A sources.

\subsubsection{The distribution of $P$ and $e$}\label{sec:result-paramter-orbital}

Parameter peaks and 68\% intervals were estimated using Gaussian kernel density estimation (KDE), with $e$ evaluated in linear space and the other parameters in logarithmic space. The intervals were measured on either side of each peak and truncated at the sample boundaries. The orbital periods span $\sim$39.47--1858.81 days, with a distribution skewed toward longer periods and peaking at $\sim$1321.60 days (68\% interval of $\sim$487.88--1651.17 days). This peak is sample-limited and does not represent the intrinsic period peak of Ba stars. The eccentricities span $\sim$0.006--0.630, with a distribution skewed toward lower values and peaking at $\sim$0.07 (68\% interval of $\sim$0.03--0.24).

In the $P$--$e$ diagram (Figure~\ref{fig:q-P-e}), 12 sources lie above the conservative Ba/S envelope \citep{Jorissen+1998, Van-der-Swaelmen+2017}:
\begin{equation}\label{equ:e-P}
e =
\begin{cases}
0.16, & \log P < 2.47 \\[4pt]
-2.90 + 1.71\log P - 0.19(\log P)^2, & \log P \ge 2.47.
\end{cases}
\end{equation}
This envelope reflects eccentricity damping during mass transfer. Sources above it deviate from this classical picture and may follow different evolutionary pathways. If the orbital solutions of these high-eccentricity systems are reliable and their classifications as Ba stars are confirmed, they could serve as candidates for studies of white-dwarf kicks \citep{Izzard+2010} or eccentricity pumping by circumbinary disks \citep{Dermine+2013}, although disk resonances alone may be insufficient to explain the observed eccentricities \citep{Oomen+2020}. These systems also complement the high-eccentricity AGB binaries identified using Gaia DR4 by \citet{Decin+2026}, suggesting that high eccentricities may survive before or during mass transfer. An avoidance region is also present in our sample at $P \gtrsim 1000$ days, but its upper eccentricity boundary is $\sim$0.04, below the classical value of 0.07, possibly owing to the limited period coverage of our sample.

\subsubsection{Mass and Mass-Ratio Distributions}\label{sec:result-paramter-mass}

Using the inclinations from the direct orbital fits, the component masses were calculated. All compact companions are less massive than their Ba star primaries, with no systems having $q>1$. The mass ratio $q$ spans $\sim$0.14--0.84, peaking at $\sim$0.46 (68\% interval of $\sim$0.31--0.62). This is slightly higher than the values of $\sim$0.3 and $\sim$0.33 ($\sigma=0.065$) reported by \citet{Van-der-Swaelmen+2017} and \citet{Escorza+2017}, respectively, but consistent with both within the uncertainties. Both previous estimates assumed random orbital inclinations.

The inclination-corrected mass function $f_M$ is positively correlated with $q$ and spans $\sim$0.003--0.391 $M_{\odot}$, with a unimodal distribution peaking at $\sim$0.07 $M_{\odot}$ (68\% interval of $\sim$0.03--0.12 $M_{\odot}$). This peak is close to the median of $\sim$0.077 $M_{\odot}$ reported by \citet{Escorza+2019} for Ba dwarfs/CH subgiants, who denote the same quantity by $Q$. Unlike the bimodal distribution reported by \citet{Jorissen+2019} (also denoted by $Q$), with peaks at $\sim$0.057 and $\sim$0.036 $M_{\odot}$ for strong and mild Ba stars, respectively, our sample shows a single broad peak, possibly because it includes both populations.

The multimodal $M_1$ distribution may reflect a mixture of strong and mild Ba stars. The peaks at $\sim$1.1 and $\sim$1.4 $M_{\odot}$ may correspond to strong Ba stars and Ba dwarfs/subgiants, respectively, with relatively high mass ratios ($q\sim0.5$--0.6), possibly resulting from efficient mass transfer. The feature around $\sim$2.7 $M_{\odot}$ may be associated with mild Ba stars, whose masses extend to $\sim$2.5--4.5 $M_{\odot}$ \citep{Mennessier+1997, Jorissen+2019}, and which have lower mass ratios ($q\sim0.25$--0.3), consistent with weaker chemical enrichment. The decline of $q$ with increasing $M_1$ in Figure~\ref{fig:distribution}(c) supports this interpretation.

Despite the mixed populations, the $M_2$ distribution has a single peak at $\sim$0.63 $M_{\odot}$ (68\% interval of $\sim$0.53--0.91 $M_{\odot}$), consistent with the characteristic white-dwarf mass of $\sim$0.64 $M_{\odot}$ reported by \citet{Escorza+2019} for Ba dwarfs/CH subgiants. The $f_M$ peak is also close to their median value.

\subsection{Candidates for Exceptionally Massive Compact Companions}\label{sec:result-large_M2}

Among the Grade A sources, seven have inferred companion masses of $M_2 \gtrsim 1.44$ $M_{\odot}$, exceeding the canonical Chandrasekhar limit \citep{Chandrasekhar1931} and making them candidates for massive compact objects. Two of these sources, Gaia DR4 6079791675129253504 and 3411590688985323520, have primary masses ($M_1$) above $\sim$5 $M_{\odot}$, with inferred companion masses ($M_2$) of $3.09 \pm 0.16$ and $2.27\pm 0.09$ $M_{\odot}$, respectively. Standard AGB mass-transfer models suggest that AGB stars more massive than $\sim$4.5 $M_{\odot}$ are unlikely to produce sufficient $s$-process elements to form Ba stars \citep{Sarmah+2026}. Their classification as genuine Ba stars therefore warrants further confirmation. Notably, the inferred companion mass ($M_2 = 3.09 \pm 0.16$ $M_{\odot}$) of Gaia DR4 6079791675129253504 falls within the proposed black-hole mass gap \citep{Shao2022}, making it an interesting black-hole candidate irrespective of its Ba star classification.

The remaining five sources (Gaia DR4 5955189584328400384, 6374852561104243840, 6420461918334416000, 6759389362595509248, and 4825523167263265664) are promising candidates for massive WDs or neutron stars (NSs). High-resolution optical interferometric imaging could constrain the companion's contribution to the observed light, helping to distinguish an NS from a main-sequence or WD companion. Such observations could provide a key test of the companion's nature \citep{Rowan+2026}.

Grade B sources with possible massive compact companions are also listed for reference: Gaia DR4 6087759526657902464, 3337834353779474432, 6734820195484477952, and 5339073433342360320 (see Table~\ref{tab:ba_sample}).

\section{SUMMARY}

Orbital elements and component masses of Ba star binaries were derived through joint fitting of Gaia DR4 multi-epoch astrometry and radial velocities (RVs), with orbital inclinations determined directly from the fits. A total of 180 orbital solutions were obtained, including 148 Grade A and 32 Grade B sources. The main results for the Grade A sample are summarized as follows:

\begin{enumerate}
\item[1] Twelve sources lie above the conservative Ba/S envelope in the orbital period--eccentricity diagram, potentially indicating alternative evolutionary pathways.

\item[2] The mass ratio, inclination-corrected mass function, and companion-mass distributions peak at $\sim$0.46, $\sim$0.07, and $\sim$0.63 $M_{\odot}$, respectively, with corresponding 68\% intervals of $\sim$0.31--0.62, $\sim$0.03--0.12, and $\sim$0.53--0.91 $M_{\odot}$.

\item[3] Five systems are identified as candidates for Ba star binaries hosting massive white dwarfs or neutron stars: Gaia DR4 5955189584328400384, 6374852561104243840, 6420461918334416000, 6759389362595509248, and 4825523167263265664.
\end{enumerate}

\begin{acknowledgments}
This work was funded by the National
Key R\&D Program of China (grant No. 2024YFA1611504);
the NSFC grants 12403077, 12503071; the Quantum Science and Technology National Science and Technology Major Project (grant No. 2024ZD0300304). This work is also partially supported by Hunan Provincial Department of Education Key Laboratory of Information Detection and Intelligent Processing Technology, and by Applied Characteristic Subject of Hunan Province ``Electronic Science and Technology". This work has made use of data from the European Space Agency (ESA) mission \emph{Gaia} (\url{www.cosmos.esa.int/gaia}), processed by the Gaia Data Processing and Analysis Consortium (DPAC, \url{www.cosmos.esa.int/web/gaia/dpac/consortium}). 
\end{acknowledgments}

\bibliography{sample701}{}
\bibliographystyle{aasjournalv7}


\end{document}